\documentclass[11pt, twocolumn, tighten]{aastex63}

\usepackage{hyperref}
\usepackage{float}
\usepackage{longtable}
\usepackage{amsmath}
\usepackage{amssymb}
\usepackage{url}
\usepackage{diagbox}
\usepackage{graphicx}

\usepackage[l3]{csvsimple}

\begin{document}
\title{The HI Circumgalactic Medium of Green Valley Galaxies \\ Probed with DESI and HST/COS}
\correspondingauthor{Jin-Tong Feng, Ting-Wen Lan}
\email{r13244001@ntu.edu.tw, twlan@ntu.edu.tw}
\author{Jin-Tong Feng}
\affiliation{Graduate Institute of Astrophysics, National Taiwan University, No. 1, Sec. 4, Roosevelt Rd., Taipei 10617, Taiwan}
\affiliation{Department of Physics and Center for Theoretical Physics, National Taiwan University, No. 1, Sec. 4, Roosevelt Rd., Taipei 10617, Taiwan}

\author[0000-0001-8857-7020]{Ting-Wen Lan}
\affiliation{Graduate Institute of Astrophysics, National Taiwan University, No. 1, Sec. 4, Roosevelt Rd., Taipei 10617, Taiwan}
\affiliation{Department of Physics and Center for Theoretical Physics, National Taiwan University, No. 1, Sec. 4, Roosevelt Rd., Taipei 10617, Taiwan}
\affiliation{Institute of Astronomy and Astrophysics, Academia Sinica, No. 1, Sec. 4, Roosevelt Rd., Taipei 10617, Taiwan}

\author[0000-0002-7738-6875]{J. Xavier Prochaska}
\affiliation{Department of Astronomy and Astrophysics, University of California at Santa Cruz, 1156 High Street, Santa Cruz, CA 95064, USA}
\affiliation{University of California Observatories, Lick Observatory, 1156 High Street, Santa Cruz, CA 95064, USA}
\affiliation{Kavli Institute for the Physics and Mathematics of the Universe, University of Tokyo, Kashiwa 277-8583, Japan}
\affiliation{Division of Science, National Astronomical Observatory of Japan,2-21-1 Osawa, Mitaka, Tokyo 181-8588, Japan}

\author[0000-0002-0196-3496]{Yu-Ling Chang}
\affiliation{Graduate Institute of Astrophysics, National Taiwan University, No. 1, Sec. 4, Roosevelt Rd., Taipei 10617, Taiwan}

\author{J.~Aguilar}
\affiliation{Lawrence Berkeley National Laboratory, 1 Cyclotron Road, Berkeley, CA 94720, USA}
\author[0000-0001-6098-7247]{S.~Ahlen}
\affiliation{Department of Physics, Boston University, 590 Commonwealth Avenue, Boston, MA 02215 USA}
\author[0000-0001-7600-5148]{E.~Armengaud}
\affiliation{IRFU, CEA, Universit\'{e} Paris-Saclay, F-91191 Gif-sur-Yvette, France}
\author[0000-0001-5998-3986]{A.~Aviles}
\affiliation{Instituto Avanzado de Cosmolog\'{\i}a A.~C., San Marcos 11 - Atenas 202. Magdalena Contreras. Ciudad de M\'{e}xico C.~P.~10720, M\'{e}xico}
\affiliation{Instituto de Ciencias F\'{\i}sicas, Universidad Nacional Aut\'onoma de M\'exico, Av. Universidad s/n, Cuernavaca, Morelos, C.~P.~62210, M\'exico}
\author[0000-0003-0467-5438]{F.~Beutler}
\affiliation{Institute for Astronomy, University of Edinburgh, Royal Observatory, Blackford Hill, Edinburgh EH9 3HJ, UK}
\author[0000-0001-9712-0006]{D.~Bianchi}
\affiliation{Dipartimento di Fisica ``Aldo Pontremoli'', Universit\`a degli Studi di Milano, Via Celoria 16, I-20133 Milano, Italy}
\affiliation{INAF-Osservatorio Astronomico di Brera, Via Brera 28, 20122 Milano, Italy}
\author{D.~Brooks}
\affiliation{Department of Physics \& Astronomy, University College London, Gower Street, London, WC1E 6BT, UK}
\author{R.~Canning}
\affiliation{Institute of Cosmology and Gravitation, University of Portsmouth, Dennis Sciama Building, Portsmouth, PO1 3FX, UK}
\author[0000-0003-3044-5150]{A.~Carnero Rosell}
\affiliation{Departamento de Astrof\'{\i}sica, Universidad de La Laguna (ULL), E-38206, La Laguna, Tenerife, Spain}
\affiliation{Instituto de Astrof\'{\i}sica de Canarias, C/ V\'{\i}a L\'{a}ctea, s/n, E-38205 La Laguna, Tenerife, Spain}
\author{T.~Claybaugh}
\affiliation{Lawrence Berkeley National Laboratory, 1 Cyclotron Road, Berkeley, CA 94720, USA}
\author[0000-0002-2169-0595]{A.~Cuceu}
\affiliation{Lawrence Berkeley National Laboratory, 1 Cyclotron Road, Berkeley, CA 94720, USA}
\author[0000-0002-1769-1640]{A.~de la Macorra}
\affiliation{Instituto de F\'{\i}sica, Universidad Nacional Aut\'{o}noma de M\'{e}xico,  Circuito de la Investigaci\'{o}n Cient\'{\i}fica, Ciudad Universitaria, Cd. de M\'{e}xico  C.~P.~04510,  M\'{e}xico}
\author[0000-0002-5665-7912]{Biprateep~Dey}
\affiliation{Department of Astronomy \& Astrophysics, University of Toronto, Toronto, ON M5S 3H4, Canada}
\affiliation{Department of Physics \& Astronomy and Pittsburgh Particle Physics, Astrophysics, and Cosmology Center (PITT PACC), University of Pittsburgh, 3941 O'Hara Street, Pittsburgh, PA 15260, USA}
\author{P.~Doel}
\affiliation{Department of Physics \& Astronomy, University College London, Gower Street, London, WC1E 6BT, UK}
\author[0000-0002-2890-3725]{J.~E.~Forero-Romero}
\affiliation{Departamento de F\'isica, Universidad de los Andes, Cra. 1 No. 18A-10, Edificio Ip, CP 111711, Bogot\'a, Colombia}
\affiliation{Observatorio Astron\'omico, Universidad de los Andes, Cra. 1 No. 18A-10, Edificio H, CP 111711 Bogot\'a, Colombia}
\author[0000-0001-9632-0815]{E.~Gaztañaga}
\affiliation{Institut d'Estudis Espacials de Catalunya (IEEC), c/ Esteve Terradas 1, Edifici RDIT, Campus PMT-UPC, 08860 Castelldefels, Spain}
\affiliation{Institute of Cosmology and Gravitation, University of Portsmouth, Dennis Sciama Building, Portsmouth, PO1 3FX, UK}
\affiliation{Institute of Space Sciences, ICE-CSIC, Campus UAB, Carrer de Can Magrans s/n, 08913 Bellaterra, Barcelona, Spain}
\author[0000-0003-3142-233X]{Satya~{Gontcho A Gontcho}}
\affiliation{University of Virginia, Department of Astronomy, Charlottesville, VA 22904, USA}
\author{G.~Gutierrez}
\affiliation{Fermi National Accelerator Laboratory, PO Box 500, Batavia, IL 60510, USA}
\author[0000-0002-9136-9609]{H.~K.~Herrera-Alcantar}
\affiliation{Institut d'Astrophysique de Paris. 98 bis boulevard Arago. 75014 Paris, France}
\affiliation{Center for Cosmology and AstroParticle Physics, The Ohio State University, 191 West Woodruff Avenue, Columbus, OH 43210, USA}
\affiliation{Department of Astronomy, The Ohio State University, 4055 McPherson Laboratory, 140 W 18th Avenue, Columbus, OH 43210, USA}
\affiliation{IRFU, CEA, Universit\'{e} Paris-Saclay, F-91191 Gif-sur-Yvette, France}
\affiliation{The Ohio State University, Columbus, 43210 OH, USA}
\author[0000-0002-0000-2394]{S.~Juneau}
\affiliation{NSF NOIRLab, 950 N. Cherry Ave., Tucson, AZ 85719, USA}
\author{R.~Kehoe}
\affiliation{Department of Physics, Southern Methodist University, 3215 Daniel Avenue, Dallas, TX 75275, USA}
\author[0000-0002-1134-9035]{O.~Lahav}
\affiliation{Department of Physics \& Astronomy, University College London, Gower Street, London, WC1E 6BT, UK}
\author[0000-0003-1838-8528]{M.~Landriau}
\affiliation{Lawrence Berkeley National Laboratory, 1 Cyclotron Road, Berkeley, CA 94720, USA}
\author[0000-0001-7178-8868]{L.~Le~Guillou}
\affiliation{Sorbonne Universit\'{e}, CNRS/IN2P3, Laboratoire de Physique Nucl\'{e}aire et de Hautes Energies (LPNHE), FR-75005 Paris, France}
\author[0000-0003-4962-8934]{M.~Manera}
\affiliation{Departament de F\'{i}sica, Serra H\'{u}nter, Universitat Aut\`{o}noma de Barcelona, 08193 Bellaterra (Barcelona), Spain}
\affiliation{Institut de F\'{i}sica d’Altes Energies (IFAE), The Barcelona Institute of Science and Technology, Edifici Cn, Campus UAB, 08193 Bellaterra (Barcelona), Spain}
\author[0000-0002-1125-7384]{A.~Meisner}
\affiliation{NSF NOIRLab, 950 N. Cherry Ave., Tucson, AZ 85719, USA}
\author[0000-0002-6610-4836]{R.~Miquel}
\affiliation{Instituci\'{o} Catalana de Recerca i Estudis Avan\c{c}ats, Passeig de Llu\'{\i}s Companys, 23, 08010 Barcelona, Spain}
\affiliation{Institut de F\'{i}sica d’Altes Energies (IFAE), The Barcelona Institute of Science and Technology, Edifici Cn, Campus UAB, 08193 Bellaterra (Barcelona), Spain}
\author[0000-0002-2733-4559]{J.~Moustakas}
\affiliation{Department of Physics and Astronomy, Siena University, 515 Loudon Road, Loudonville, NY 12211, USA}
\author[0000-0001-9070-3102]{S.~Nadathur}
\affiliation{Institute of Cosmology and Gravitation, University of Portsmouth, Dennis Sciama Building, Portsmouth, PO1 3FX, UK}
\author[0000-0002-4637-2868]{E.~Paillas}
\affiliation{Instituto de Estudios Astrof\'isicos, Facultad de Ingenier\'ia y Ciencias, Universidad Diego Portales, Av. Ej\'ercito Libertador 441, Santiago, Chile}
\author[0000-0002-0644-5727]{W.~J.~Percival}
\affiliation{Department of Physics and Astronomy, University of Waterloo, 200 University Ave W, Waterloo, ON N2L 3G1, Canada}
\affiliation{Perimeter Institute for Theoretical Physics, 31 Caroline St. North, Waterloo, ON N2L 2Y5, Canada}
\affiliation{Waterloo Centre for Astrophysics, University of Waterloo, 200 University Ave W, Waterloo, ON N2L 3G1, Canada}
\author[0000-0001-7145-8674]{F.~Prada}
\affiliation{Instituto de Astrof\'{i}sica de Andaluc\'{i}a (CSIC), Glorieta de la Astronom\'{i}a, s/n, E-18008 Granada, Spain}
\author[0000-0001-6979-0125]{I.~P\'erez-R\`afols}
\affiliation{Departament de F\'isica, EEBE, Universitat Polit\`ecnica de Catalunya, c/Eduard Maristany 10, 08930 Barcelona, Spain}
\author[0000-0002-3500-6635]{C.~Ravoux}
\affiliation{Universit\'{e} Clermont-Auvergne, CNRS, LPCA, 63000 Clermont-Ferrand, France}
\author{G.~Rossi}
\affiliation{Department of Physics and Astronomy, Sejong University, 209 Neungdong-ro, Gwangjin-gu, Seoul 05006, Republic of Korea}
\author[0000-0002-0394-0896]{R.~Ruggeri}
\affiliation{Queensland University of Technology,  School of Chemistry \& Physics, George St, Brisbane 4001, Australia}
\author[0000-0002-1609-5687]{L.~Samushia}
\affiliation{Abastumani Astrophysical Observatory, Tbilisi, GE-0179, Georgia}
\affiliation{Department of Physics, Kansas State University, 116 Cardwell Hall, Manhattan, KS 66506, USA}
\author[0000-0002-9646-8198]{E.~Sanchez}
\affiliation{CIEMAT, Avenida Complutense 40, E-28040 Madrid, Spain}
\author[0000-0002-0408-5633]{C.~Saulder}
\affiliation{Max Planck Institute for Extraterrestrial Physics, Gie\ss enbachstra\ss e 1, 85748 Garching, Germany}
\author{D.~Schlegel}
\affiliation{Lawrence Berkeley National Laboratory, 1 Cyclotron Road, Berkeley, CA 94720, USA}
\author[0000-0002-3461-0320]{J.~Silber}
\affiliation{Lawrence Berkeley National Laboratory, 1 Cyclotron Road, Berkeley, CA 94720, USA}
\author[0000-0002-2949-2155]{M.~Siudek}
\affiliation{Institute of Space Sciences, ICE-CSIC, Campus UAB, Carrer de Can Magrans s/n, 08913 Bellaterra, Barcelona, Spain}
\affiliation{Instituto de Astrof\'{\i}sica de Canarias, C/ V\'{\i}a L\'{a}ctea, s/n, E-38205 La Laguna, Tenerife, Spain}
\author[0000-0003-1704-0781]{G.~Tarl\'{e}}
\affiliation{University of Michigan, 500 S. State Street, Ann Arbor, MI 48109, USA}
\author{B.~A.~Weaver}
\affiliation{NSF NOIRLab, 950 N. Cherry Ave., Tucson, AZ 85719, USA}
\author[0000-0002-6684-3997]{H.~Zou}
\affiliation{National Astronomical Observatories, Chinese Academy of Sciences, A20 Datun Road, Chaoyang District, Beijing, 100101, P.~R.~China}

% \collaboration{33}{(DESI Collaboration)}

\begin{abstract}
We investigate the neutral hydrogen (HI) distribution in the circumgalactic medium (CGM) of green valley galaxies. 
To do so, we construct galaxy-quasar pairs by combining the bright galaxy sample from the Dark Energy Spectroscopic Instrument (DESI) and the archival quasar dataset obtained by the Cosmic Origins Spectrograph (COS) on the Hubble Space Telescope. In total, we identify 542 star-forming, 126 green valley, and 377 passive galaxies with background quasars within 500 kpc or twice the virial radius
($2 \rm r_{vir}$) and measure the HI column density, gas covering fraction, and gas kinematics around them. Our results show that the HI covering fraction generally correlates with stellar mass for each type of galaxies, while significant differences are observed between the HI covering fractions of these three galaxy populations. We find that the HI covering fraction with $\rm N_{HI}>10^{14} \, cm^{-2}$ around star-forming galaxies is higher than that around passive galaxies by a factor of 1.5-2, consistent with previous results. The HI covering fraction of green valley galaxies lies between those of star-forming and passive galaxies and exhibits a radial dependence. Within $\sim$0.8 $\rm r_{vir}$, the HI covering fraction of green valley galaxies is similar to that of star-forming galaxies, while beyond 0.8 $\rm r_{vir}$, the HI covering fraction of green valley galaxies is consistent with that of passive galaxies. These observed properties suggest that the transformation of the cool CGM properties at the halo scale precedes the complete transformation of galaxy colors.
\end{abstract}
\keywords{Green valley galaxies (683)	
, Circumgalactic medium (1879), Galaxy quenching (2040)}

\section{Introduction}
Galaxy evolution is closely linked to the cycling of baryons between galaxies and their surrounding environments \citep[see][for a review]{peroux_ANAA}. 
The circumgalactic medium (CGM), the multiphase gas reservoir, between galaxies and the intergalactic medium, is expected to contain signatures of the baryon cycle and co-evolve with galaxies across cosmic time \citep[see][for a review]{Tumlinson2017AA_CGM, Crain_ANAA}.
Understanding the physical properties of the CGM and their connections with galaxy properties are, therefore, crucial for identifying the mechanisms that drive galaxy evolution and the transformation of galaxy types from star-forming to passive galaxies \citep[see][for a review]{Tumlinson2017AA_CGM, Whitaker_2026}. 

To probe the connections between galaxies and the CGM, absorption-line spectroscopy has been used to search for gas absorption line features in the spectra of quasars with sightlines intercepting the CGM of foreground galaxies \citep[e.g.,][]{Bergeron_1986, Steidel_1994, Churchill_1996, Chen_2010, Nielsen_2013, Werk_2013,  Schroetter_2016, Peroux_2019, Dutta_2020, Chang_2024, Lan_2025, Dutta_2025, Chang_2026}. Results have shown that the dichotomy of galaxy types \citep[e.g.,][]{Baldry_2004} is reflected in the properties of the CGM in different phases. For example, \citet{Tumlinson2013} show that while neutral hydrogen is both detected around star-forming and passive galaxies, the gas detection rate around passive galaxies is lower than the detection rate around star-forming galaxies \citep[see also][]{Thom_2012, Borthakur_2016}. Similar trends are observed in the gas traced by CaII \citep[e.g.,][]{virialradius, ng2025}, MgII \citep[e.g.,][]{Bordoloi_2011, Lan2014ApJ, Lan_2018, Lan_2020, Huang_2021}, CIV \citep[e.g.,][]{Bordoloi_2014, Garza_2025}, and OVI \citep[e.g.,][]{Tumlinson_2011, Tchernyshyov_2023}, indicating that the transformation of galaxy types links to the transformation of the CGM properties.

However, most of the CGM studies have focused on separating galaxies into two types, star-forming and passive galaxies, while there is another galaxy population in between, called green valley galaxies \citep[e.g.,][]{Wyder_2007, salim_gv}. Green valley galaxies are considered as galaxies during the transformation from star-forming to passive galaxies and therefore, their galaxy and gas properties carry information of the quenching mechanisms \citep[e.g.,][]{Nogueira_2018, Trussler_2020, Brownson_2020, ALMaQUEST, Lin_2026}. 
Nevertheless, due to their relative low abundance in the Universe,  only a few studies explore the CGM properties of green valley galaxies. For example, \citet[][]{Kacprzak_2020} investigate the CGM of green valley galaxies with a single galaxy-quasar pair. Their results show no gas detection around the galaxy, suggesting that the quenching of the galaxy is possibly due to the lack of gas supply. Recently, \citet{Wu2026_MgII} explore the MgII gas distribution as a function of specific star-formation rate (sSFR) of galaxies covering from star-forming, green valley, and passive galaxies with 716 galaxy-quasar pairs. Their results show that MgII absorption strength correlates with the sSFR. Star-forming galaxies exhibit stronger absorption lines and the absorption strength decreases continuously from star-forming, green valley to passive galaxies, indicating that the cool CGM traced by MgII follows the star-formation activities of galaxies. From the theoretical side, the SIMBA simulations also show that the HI column density distribution around green valley galaxies is similar to the distribution around passive galaxies, suggesting that the quenching mechanisms affect the CGM properties prior to completely stopping the star-formation of the galaxies \citep{2023MNRAS.519.5514A}. 

In this letter, we investigate the neutral hydrogen CGM properties of green valley galaxies with a statistical sample to explore whether or not the CGM properties of green valley galaxies are similar to that of star-forming or passive galaxies. We combine the large galaxy sample provided by the Dark Energy Spectroscopic Instrument \citep[DESI,][]{DESI_instrument_2022} and the archival quasar spectra \citep[][]{cosarchive} from the Cosmic Origins Spectrograph (COS) on the Hubble Space Telescope (HST) and build a sample of $\sim1,000$ galaxy-quasar pairs,  including $542$ star-forming, $126$ green valley, and $377$ passive galaxies with quasar spectra having sufficient S/N for measuring neutral hydrogen column density. We measure the neutral hydrogen gas distributions around these three types of galaxies and compare their similarity to inform the possible quenching mechanisms. 

This paper is organized as follows: Section 2 describes the data analysis. We report our findings in Section 3 and discuss the implications in Section 4. The results are summarized in Section 5. We adopt a flat $\Lambda$CDM cosmology with $h=0.6932$ and $\Omega_m=0.2865$ \citep[][]{2013ApJS..208...19H}. Magnitudes are in AB system and reddening-corrected with \citet{SFD98}. 

\section{Data Analysis}
We use two datasets, a large galaxy sample from the Dark Energy Spectroscopic Instrument (DESI) as foreground galaxies and the archival quasar spectra collected by the Cosmic Origins Spectrograph (COS) on the Hubble Space Telescope (HST), to construct galaxy-quasar pairs and probe the neutral hydrogen absorption lines. In the following, we describe the two datasets and the analysis procedures for classifying galaxies and measuring the absorption line properties. 
\subsection{DESI bright galaxy sample}
DESI is a stage-IV cosmological survey designed to probe the expansion history of the Universe and to investigate the nature of  dark energy
\citep[][]{levi2013, desi2016b, desi2016a, DESI_instrument_2022}. 
To this end, DESI collects tens of millions of spectra of galaxies and quasars, using an instrument that can observe 5,000 sources at the same time \citep[][]{DESI_instrument_2022,miller2023, Poppett2024}. This allows DESI to map the 3D distributions of sources across the sky from which one can detect the signals of baryon acoustic oscillation (BAO) for constraining the equation of state of dark energy \citep[e.g.,][]{DESI2024.VII.KP7B}. The survey operations are detailed in \citet{Schlafly_2023} and the spectroscopic data is calibrated by the dedicated pipeline \citep{Guy_2023}.

Among the extragalactic targets of DESI,  we use the galaxies observed by the bright galaxy survey \citep[BGS,][]{Hahn2023}.
The selection consists of two categories, BGS bright and BGS faint. 
The BGS bright galaxies are magnitude-limit sample with the observed r-band magnitude smaller than 19.5. On the other hand, fainter galaxies with observed r-band magnitude between 19.5 and 20.175 together with additionally color selections are in the BGS faint sample. 

We select BGS galaxies from the DESI Data Release 2 dataset (observations over three years) with redshifts from 0.05 to 0.45. The catalog is constructed following the procedure and structure of the Data release 1 \citep{KP3s15-Ross, DESI2024.I.DR1} and the cosmological measurements from DR2 are presented in \citet{DR2_cosmology}. 
We further select galaxies with $\Delta \chi^2 >40$, an indicator used for evaluating the reliability of redshifts \citep[][]{BGSandchi2}, and with no warning flag given by the pipeline. Finally, following the procedure in \citet[][]{Chang_2026}
we use g, r, z,  WISE1, WISE2, WISE3, and WISE4 bands \citep[][]{dey_2019, Wright_2010} and perform spectral energy distribution (SED) fitting with the CIGALE package \citep[][]{Boquien_2019} to estimate the physical properties, including stellar mass, star-formation rate (SFR), rest-frame NUV-r, and their uncertainties.

\begin{figure}
\centering
\includegraphics[width=\linewidth]{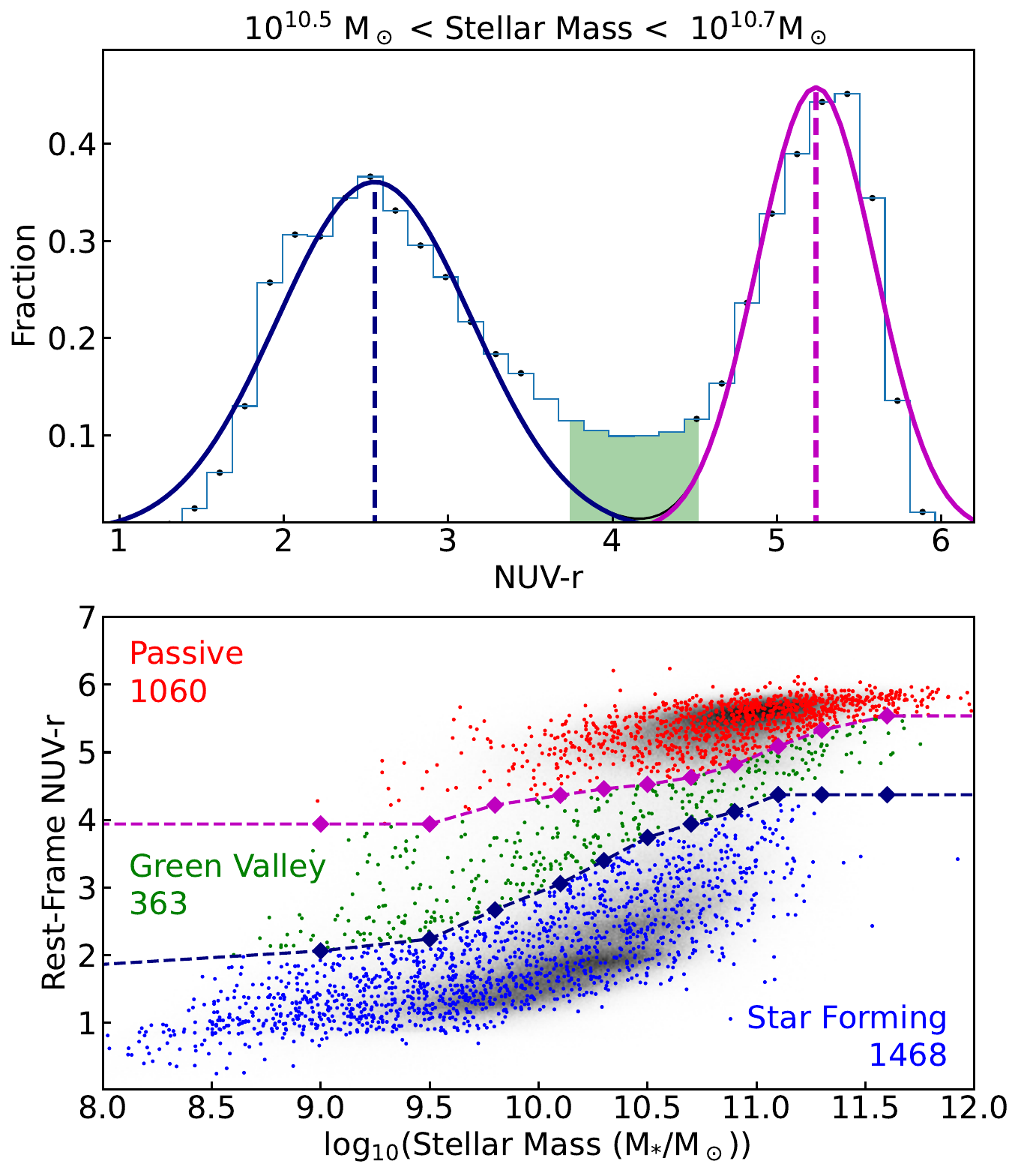}
\caption{Distributions of NUV-r and NUV-r with stellar mass for the BGS galaxies. The upper panel shows NUV-r distribution of galaxies with a fixed stellar mass range. We fit the NUV-r distribution with two Gaussian distributions representing blue (blue line) and red (magenta line) galaxies with galaxies in between masked. Galaxies with colors $2\sigma$ away from the two best-fit distributions are identified as green valley galaxies (green shaded region). With this method, the lower panel shows the rest-frame NUV-r as a function of stellar mass of galaxies and the boundaries separating star-forming, green valley and passive galaxies.}%% 
\label{separation}
\end{figure}

\begin{figure*}
\centering
\includegraphics[width=0.9\linewidth]{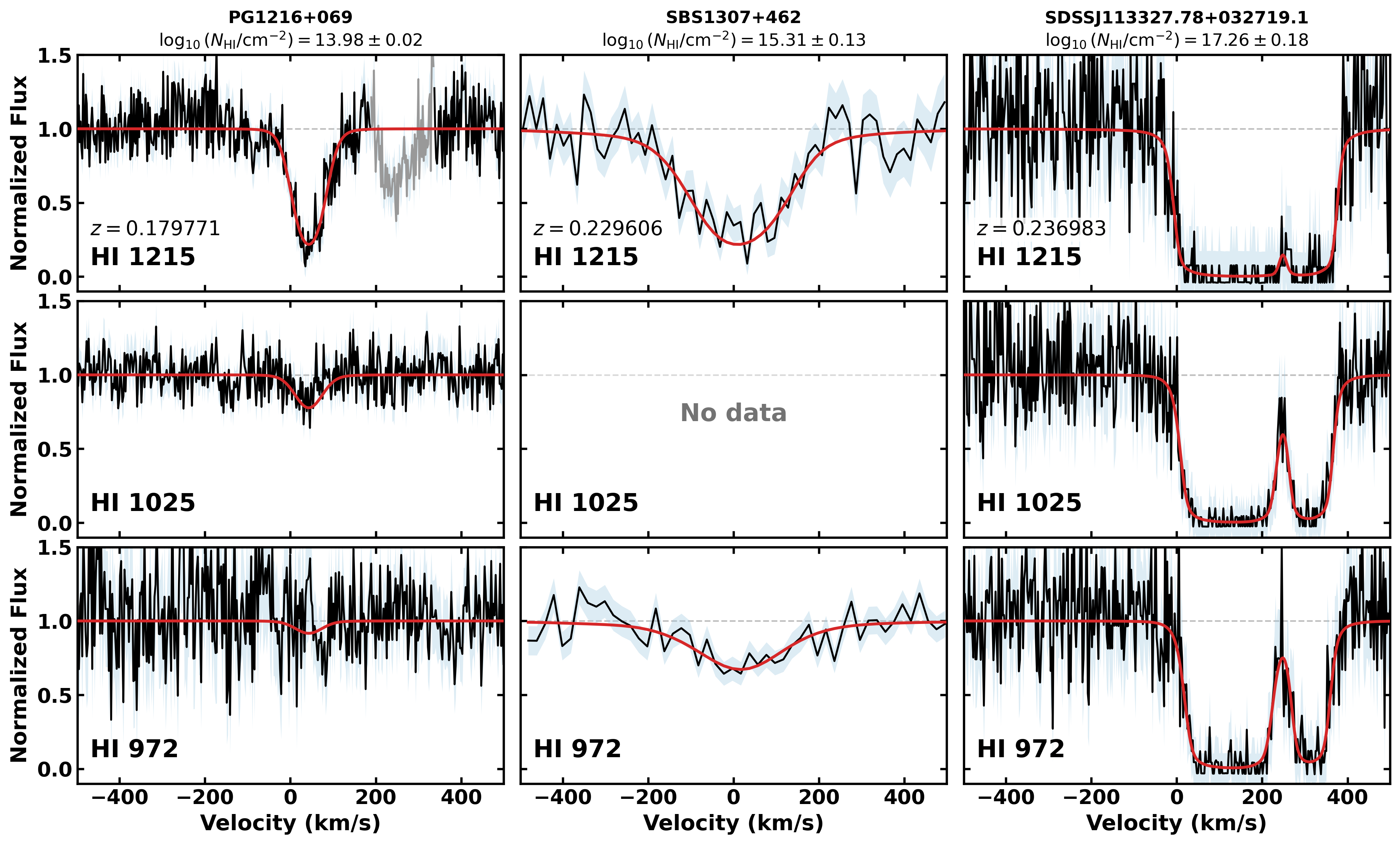}
\caption{Example of normalized spectra and best-fit profiles of HI. The black and red lines are the normalized flux and the corresponding best-fit profiles. The redshifts and best-fit $N_{HI}$ are listed in the figure. The blue shaded regions are the one sigma uncertainty. Note that the spectra in the middle panels are observed by G140L with lower resolution than the other two spectra.}
\label{hi_absorber_3x3}
\end{figure*}

\subsection{COS archival quasar dataset}
To construct the galaxy-quasar pair sample, we use quasars with calibrated FUV spectroscopic measurements obtained by the COS instruments provided in the Hubble Spectroscopic Legacy Archive\footnote{\url{https://archive.stsci.edu/missions-and-data/hsla}} \citep[][]{cosarchive} in the first data release. Their redshifts are obtained via the SIMBAD platform. We use sources with FUV spectra observed by either G130M, G160M and G140L gratings. The wavelength coverages of G130M, G160M and G140L are between 900 and 1450 \AA, between 1400 and 1800 and between 900 to 2000 $\rm \AA$ respectively. The spectral resolutions of G130M and G160M are from 12,000 to 16,000 and 10,000 to 16,000 respectively. The resolution of G140L is from 1,000 to 2,000 \citep[][]{COS_DATA, green2012}. These wavelength coverages and resolutions are suitable to probe Lyman series below $z\lesssim0.4$. In total, there are 397 unique quasars (271 unique quasars with HI measurements) used in this work. 

With the DESI galaxy and COS quasar datasets, we search galaxy-quasar pairs satisfying 
\begin{enumerate}
\item  z$_{\text{QSO}}$ $>$ z$_{\text{BGS}}+0.05$;
\item Impact parameter $r_{p}< 500$ kpc or impact parameter/virial radius ($r_p$/r$_\text{vir}$) $<$ 2.
\end{enumerate}
The halo mass is estimated based on the stellar-to-halo-mass relation from \citet[][]{Moster_2012} via a Bayesian inference developed in \citet[][]{Chang_2026} and the virial radius is estimated based on \citet[][]{Bryan_1998}. 
In total, we identify 2,891 galaxy-quasar pairs. 
When there is more than one galaxies at the same redshifts matched to a quasar sightline, we assign the sightline to the galaxy with the smallest $r_{p}/r_{vir}$ value.

\subsection{Galaxy Classification}
To further identify green valley galaxies, we separate galaxies based on their stellar mass and dust-corrected NUV-r colors from CIGALE \citep[e.g.,][]{salim_gv}. 
We first divide galaxies into several mass bins. The upper panel of Figure~\ref{separation} presents the NUV–r color distribution for galaxies with stellar mass between $10^{10.5}$M$_\odot$ and $10^{10.7}$M$_\odot$. A clear bimodality is observed. We fit a double Gaussian to the histogram to separate galaxies, where we mask the valley, the low-density region between the two peaks, to isolate the effect of green valley galaxies during the fitting process. The blue and magenta solid lines represent the best-fit Gaussian distributions for star-forming and passive galaxies. The blue and magenta vertical dashed lines are the centers of these two populations. Following a similar identification scheme of green valley galaxies in \citet{Wyder_2007}, we define green valley galaxies as those galaxies lying in the color interval between the star-forming and passive populations, bounded by regions more than 2$\sigma$ away from the centers of both the star-forming and passive Gaussian fits as highlighted by the green region in the upper panel.  
We then generalize this separation scheme to all stellar mass regions to obtain complete boundaries for green valley galaxies. The lower panel of Figure~\ref{separation} shows the color distribution of galaxies as a function of stellar mass. The background gray color indicates the entire distribution of all DESI BGS galaxies. The navy blue and magenta data points are the boundaries via our separation scheme. Note that we extrapolate the boundaries for passive and star-forming boundaries in low and high mass regions when there is only one population. Applying this classification, we identify 1,468 star-forming, 363 green valley, and 1,060 passive galaxies with background QSOs.

\subsection{Continuum, Normalization, and Fitting processes}
We now describe how we measure the neutral hydrogen column density in the quasar spectra. To first estimate the continuum of the quasar spectra, we use the median-filter technique. 
We apply the first median filter with a window size (half-width) 500 pixels to capture the broad continuum features. We divide the observed spectra by the median-estimated continuum to produce normalized spectra. 
To reduce the effect of absorption and emission lines, we smooth the normalized spectra with a median filter with small 21-pixel window. We mask pixels with values larger than 1.5 or smaller than 0.7 in smooth normalized spectra. Finally, a median filter with a window size (half-width) 301 pixels is applied to the unmasked pixels of the quasar normalized spectrum. If the number of unmasked pixels is lower than four in the window of the median filter, we increase the window size until there are at least four unmasked pixels used in estimating the continuum. The final continuum is the product of two median filters, the one with 500 pixels and the other with an adaptive window size starting with 301 pixels. The final normalized spectra are the observed flux divided by the final continuum and the uncertainties are propagated through the same procedure.
During the process, we mask the spectra around 1215 and 1304 $\rm \AA$ in observed wavelength to prevent the contamination from geocoronal airglow emission, primarily Ly$\alpha$ and the OI triplet \citep{airglow}. When we perform Voigt profile fitting as discussed below, we visually inspect the continuum estimation around the absorption lines and ensure that the median filter method captures the quasar continuum. For a few cases with broad absorption lines produced by damped Lyman alpha systems, we re-estimate the continuum with Chebyshev polynomials in VoigtFit \citep[][]{voigtfit}. 

\begin{figure*}
\centering
\includegraphics[width=0.9\linewidth]{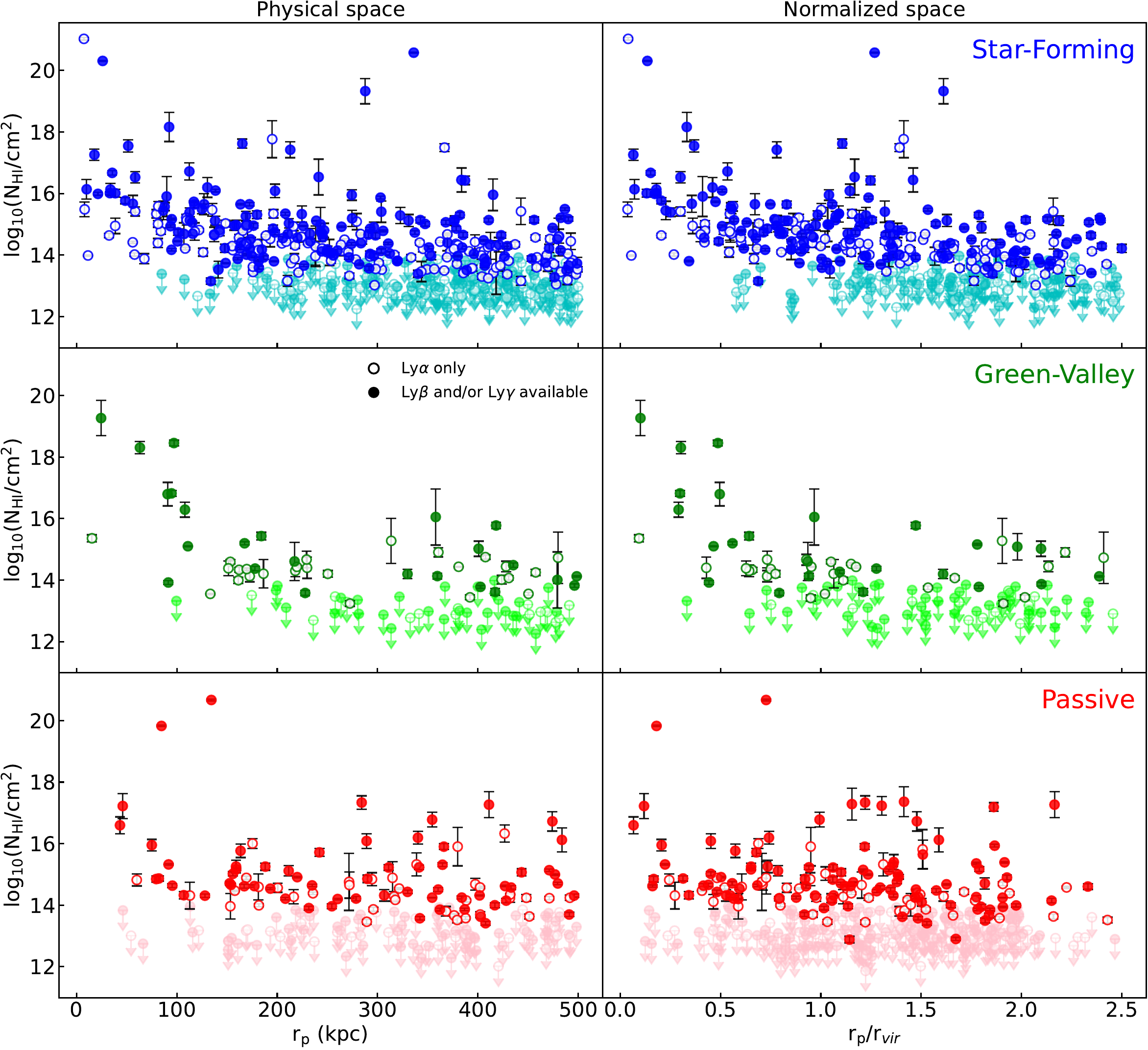}
\caption{HI column density as a function of impact parameter (left) and impact parameter over the virial radius (right). Data points represent HI column densities of the gas absorbers with one sigma uncertainty. 
The open data points are column densities based on $Ly\alpha$ absorption lines only and the solid data points are column densities with $Ly\beta$ and or $Ly\gamma$ absorption lines. 
Downward triangle data points are three sigma upper limits for non-detections.  
Blue, green, and red data points are measurements with continuum S/N that pass the thresholds around star-forming, green valley, and passive galaxies respectively.}
\label{N_HI_distance}
\end{figure*}

\begin{figure*}
\centering
\includegraphics[width=0.95\linewidth]{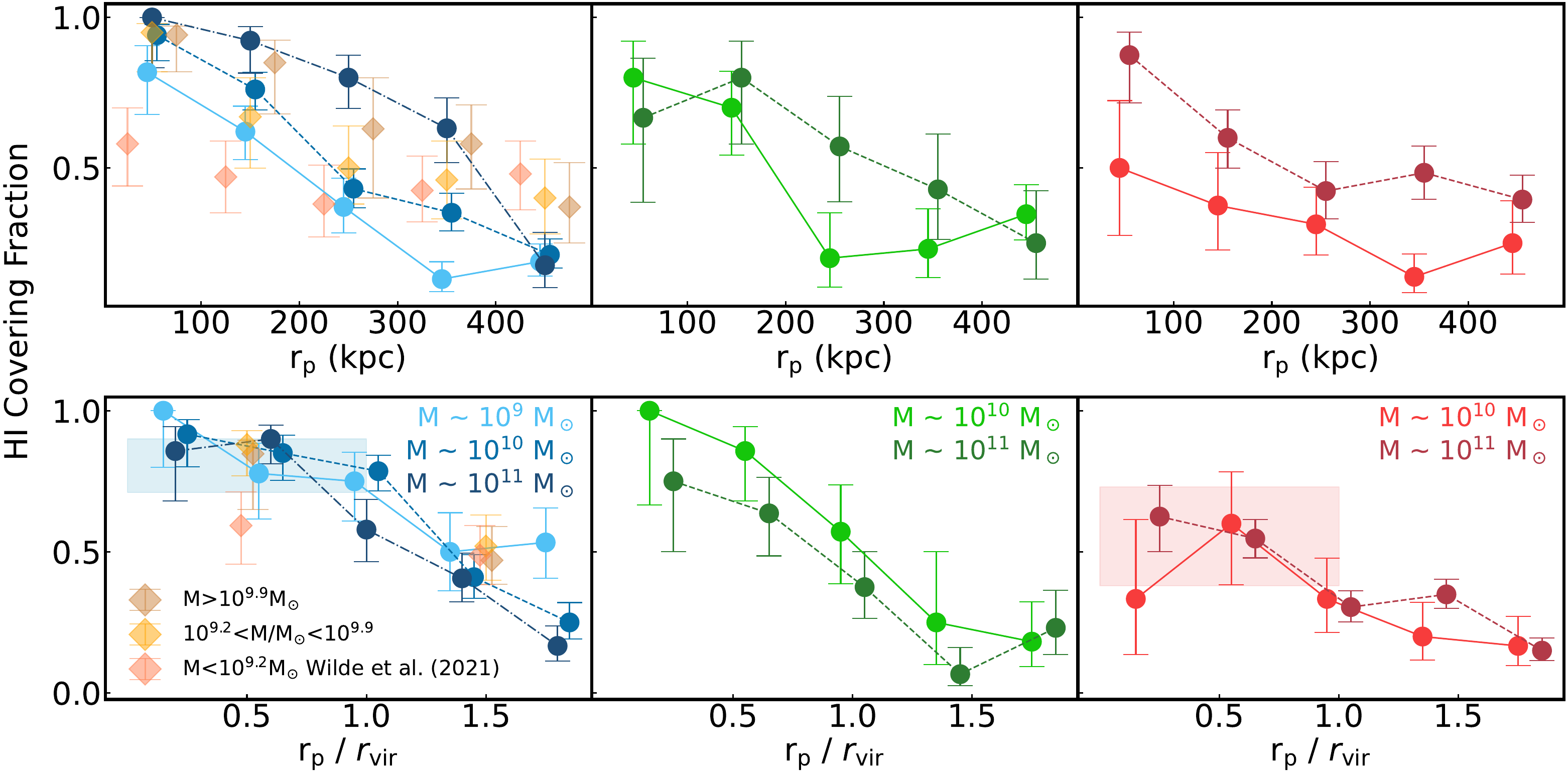}
\caption{Covering fraction as a function of impact parameter (upper) and normalized distance (lower) for star-forming (left), green valley (middle), and passive galaxies (right). We separate galaxies by their stellar mass for each type of galaxy. 
Ranges for stellar mass are from $10^8$ to $10^{9.5}$, $10^{9.5}$ to $10^{10.5}$, and $10^{10.5}$ to $10^{12}$ for star-forming galaxies. Ranges for stellar mass are from $10^8$ to $10^{10.5}$ and $10^{10.5}$ to $10^{12}$ for green valley galaxies. Ranges for stellar mass are from $10^{9.5}$ to $10^{10.5}$ and $10^{10.5}$ to $10^{12}$ for passive galaxies.
Error bars represent 68$\%$ Wilson score confidence interval. The brown, orange, and yellow data points in star-forming galaxy panels are samples from \citet[][]{Wilde_2021}. The blue and red shaded regions in normalized space are HI observed measurements around star-forming and passive galaxies from \citet[][]{Dutta_2025}.}
\label{HI_CF_M_com_all}
\end{figure*} %/Users/a33915/Documents/GV galaxy/code

\begin{figure*}
\centering
\includegraphics[width=0.8\linewidth]{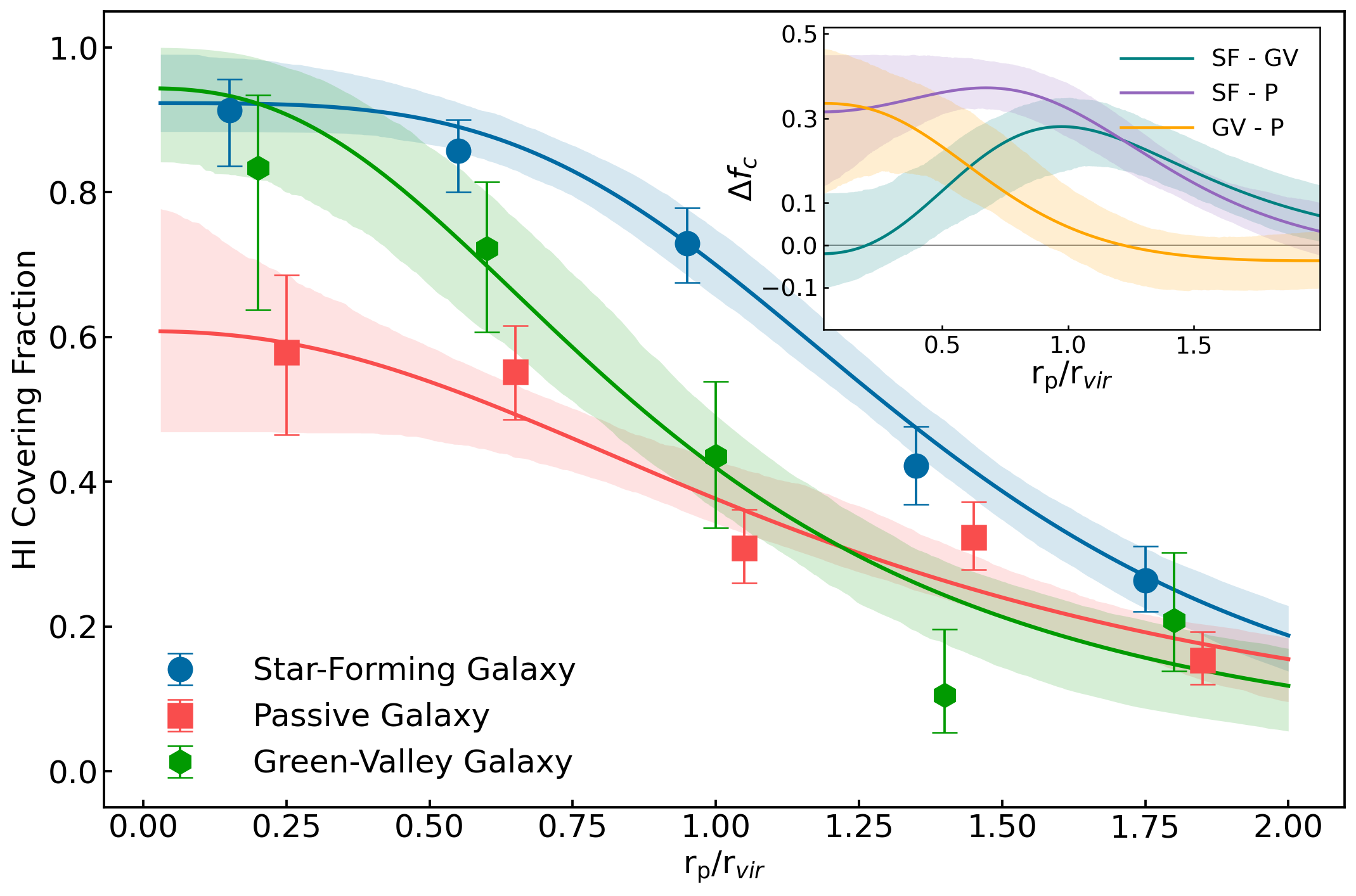}
\caption{Covering fraction as a function of normalized distance for star-forming (blue), green valley (green), and passive galaxies (red) with one sigma uncertainty from the Wilson score. The best-fit modified regression lines and 16 to 84 percentile are shown by the solid lines and the shaded region. The inset shows covering fraction differences between star-forming and green valley galaxies in blue, star-forming and passive galaxies in purple, and green valley and passive galaxies in orange.}
\label{HI_CF_type}
\end{figure*}

\begin{figure}%
\centering
\includegraphics[width=\linewidth]{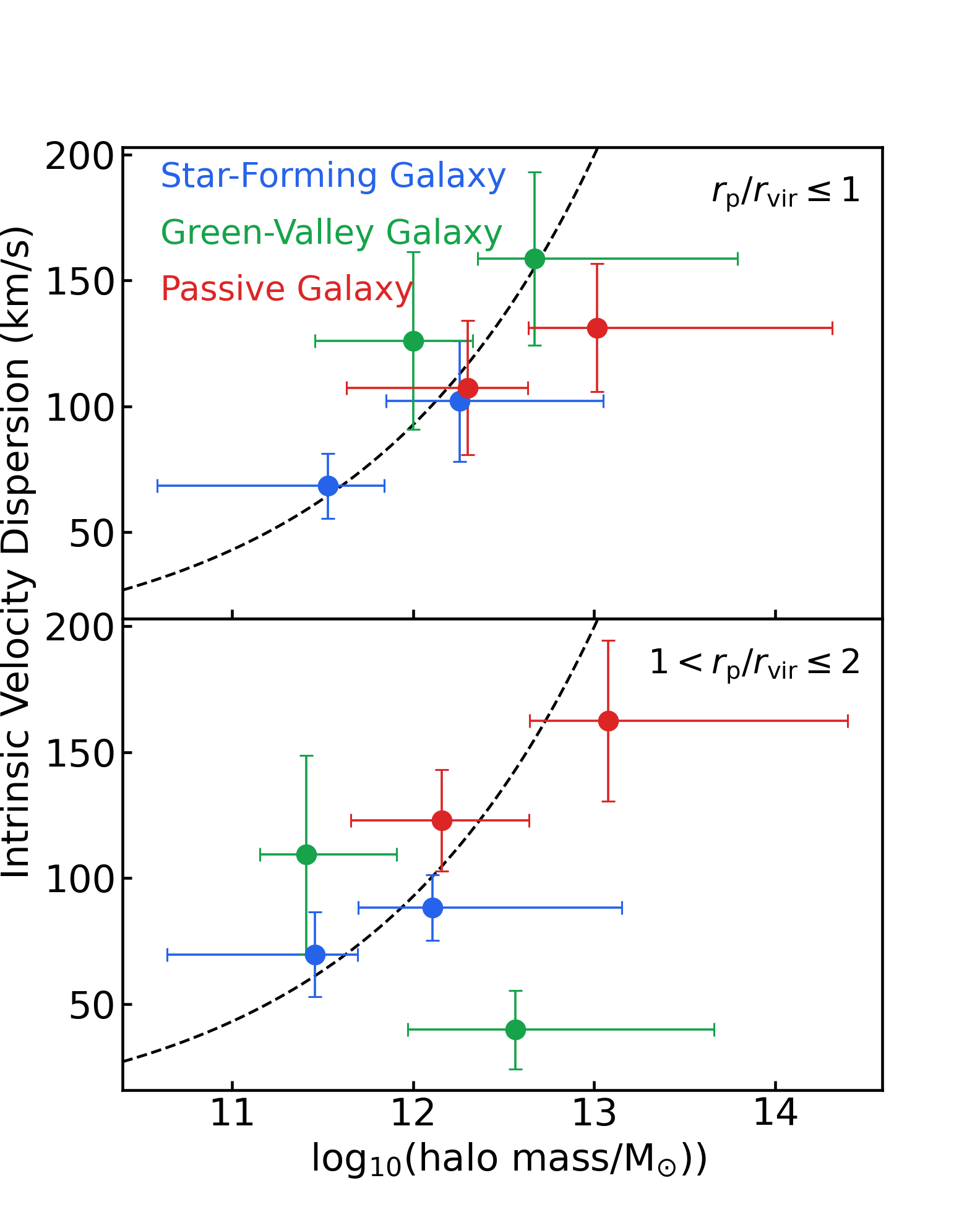}
\caption{Line-of-sight velocity dispersion as a function of halo mass. The upper panel shows the gas velocity dispersion within 1 virial radius for each type of galaxies. The lower panel shows the results for gas absorption between 1 and 2 virial radius. The average redshift uncertainty (10 km/s) of galaxies is subtracted in quadrature \citep[][]{BGSandchi2}. The uncertainty of velocity dispersion is estimated via bootstrapping. The range of halo mass indicates the halo mass bin size.}
\label{f7}
\end{figure}

With the final normalized spectra, we investigate the neutral hydrogen HI absorption lines, including Ly$\alpha$ 1215, Ly$\beta$1025, and Ly$\gamma$ 972 when they are within the spectral wavelength coverage. 
We set the windows to be $\pm$ 400 km/s with respect to the velocity of the galaxies except for (sub-)damped Lyman alpha and broad HI absorption lines in G140L due to low resolution. We fit the absorption lines with the Voigt profile using the VoigtFit package \citep[][]{voigtfit} to measure the column density (N), b-parameter (b), and the relative velocity between gas absorbers and  galaxies and the corresponding uncertainty. 
When multiple lines are available, their profiles are fitted at the same time. The line-spread function\footnote{{\url{https://github.com/spacetelescope/hst_notebooks/blob/main/notebooks/COS/LSF/LSF.ipynb}}} (LSF) is incorporated in the fitting to deal with the extended non-Gaussian wing \citep[][]{nongaussianwing}. For damped systems, we fix the b-parameter to be 20 km$/$s  \citep[e.g.,][]{Peroux2005}. 
Figure~\ref{hi_absorber_3x3} shows examples of the fitting results.

We note that for Ly$\alpha$ only absorbers with $\rm N_{HI}>10^{14.5} cm^{-2}$ \citep[e.g.,][]{Rudie2013}, the line core carries no information on $N_{\rm HI}$, and the remaining constraint from the line profile is correlated with $b$ parameters and the chosen number of components \citep[e.g.,][]{Keeney2017}. The estimated column densities and the covariance-based uncertainties from VoigtFit, should therefore be considered as approximate. Nevertheless, the covering fraction discussed below requires only that an absorber exceed $10^{14}$\,cm$^{-2}$, a condition that is not strongly affected by line saturation. Therefore, the covering fraction estimation is not sensitive to the saturated systems.

For the spectra with no detected lines, we integrate spectra over $\pm$ 30 km$/$s for G130M and G160M and $\pm$80 km$/$s for G140L (due to low spectral resolution) to estimate the upper limits of the rest equivalent width. We convert the $3\sigma$ upper limits of rest equivalent width into the $3\sigma$ upper limits of column density by adopting the curve of growth of Ly$\alpha$, Ly$\beta$ and Ly$\gamma$ absorption lines with b=20 km/s.
To assure the completeness of the covering fraction estimation discussed below, we only use quasar sightlines with sufficient continuum signal-to-noise ratios for $3\sigma$ detection of $\rm N_{HI}>10^{14} \, \rm cm^{-2}$ absorption lines. The adopted S/N thresholds per pixel of the sightlines are 1.0 (Ly$\alpha$), 1.75 (Ly$\beta$), 5.83 (Ly$\gamma$) for G130M and G160M respectively and 2.67 (Ly$\alpha$) and 7.80 (Ly$\beta$) for G140L. Ly$\gamma$ is not used to estimate the upper limits for G140L grating. These values are based on 3$\sigma$ upper limit column density estimation. For detected absorption lines, we calculate the median S/N value of the continuum with distance 1.5 to 3 \AA$\text{ }$from the transition. For the non-detection, we calculate the median S/N value within 0.5 \AA $\text{ }$ at the rest-frame of the galaxies. 
The final sample consists of 542 star-forming, 126 green valley, and 377 passive galaxies with COS spectra of background quasars that pass the S/N cuts.

\section{Results}
\subsection{HI column density and covering fraction}
We first present the distribution of HI column densities as a function of both impact parameter and normalized distance (impact parameter divided by virial radius) as shown in Figure~\ref{N_HI_distance}. One can observe 
that there is a decreasing trend of column densities toward larger distance from the galaxies. In the inner CGM ($<$0.5 $\rm r_{vir}$ or 100 kpc), both the detection rates and column densities are high, while at larger scale, the number of non-detection sightlines increases.

To quantify the gas distribution and detection rate, we estimate the gas covering fraction \citep[e.g.,][]{Bordoloi_2014},
\begin{align*}
    \text{Covering Fraction} = \frac{\text{Sightlines with $\rm log_{10}$(N$_{\text{HI}}$/$\rm cm^{-2}$) $\geq$14}}{\text{All sightlines}}
\end{align*}
the ratio between the number of detected absorption lines with column density higher than an adopted threshold and the total number of sightlines. Here we adopt $\rm N_{HI}>10^{14} \, \rm cm^{-2}$ as the threshold.

The upper panels of Figure~\ref{HI_CF_M_com_all} show covering fraction as a function of impact parameter for star-forming, green valley, and passive galaxies in different stellar mass bins. The HI covering fractions decrease as a function of impact parameters. Such a trend reflects in all stellar mass ranges and galaxy types. 
The covering fractions also increase with stellar mass, showing that massive galaxies have more extended gas distribution in physical space. On the other hand, such stellar mass dependence of each type of galaxies is largely reduced when the covering fraction is measured in the normalized space $r_{p}/r_{vir}$ as shown the lower panels of Figure~\ref{HI_CF_M_com_all}. This similarity of gas distribution in the halos has been observed in multiphase gas tracers, including CaII \citep[e.g.,][]{ng2025}, MgII \citep[e.g.,][]{Churchill_2013, Lan_2020}, and CIV \citep[e.g.,][]{Lan_2025}, suggesting that the overall gas distribution links to the gravitational potential of the halos.

We also compare similar measurements from previous studies as shown in the figure. Measurements from \citet[][]{Wilde_2021} are shown by the orange, yellow, and brown data points. 
The blue and red shaded regions are measurements from \citet[][]{Dutta_2025} within one virial radius. Our measurements are consistent with these previous measurements for both star-forming and passive galaxies. 

To further characterize the covering fractions, 
we perform a modified logistic regression, similarly to the one adopted in \citet{Schroetter_2021} and \citet{Dutta2025b}, directly on the un-binned measurements.
We consider a bernoulli random variable
\[
y =
\begin{cases}
1, & \text{if } \log_{10} N(\mathrm{HI}) \geq 14,\\
0, & \text{otherwise}.
\end{cases}
\]
within $2\, r_{vir}$. The regression model is 
\begin{align}
    \hat{y}=\mathbb{P}\left(y=1\Big|\frac{r_{p}}{r_{vir}}\right) = \frac{\kappa_0}{1+e^{t}},
\end{align}
with
\begin{align}
    t = \alpha\left(\log_{10}\left(\text{r}_\text{p}/\text{r}_{\text{vir}}\right) - \beta\right).
\end{align}
where $\kappa_0$ determines the maximum value of the covering fraction, and $\alpha$ and $\beta$ reflect the transition scale of the profile. We note that Eq. 1 is a simplified functional form, which is already sufficient to capture our covering fraction measurements, compared to the one used in \citet{Schroetter_2021} and \citet{Dutta2025b}. 

We obtain the best-fit $\kappa_0$, $\alpha$, and $\beta$ values with their corresponding uncertainties estimated via bootstrapping the sample 1000 times. 
The best-fit profiles are shown in Figure~\ref{HI_CF_type}  for star-forming, green valley, and passive galaxies in blue, green and red respectively and the best-fit parameter values are listed in Table~\ref{tab:hi-small-model-parameters}. 

With the best-fit profiles, we calculate the differences between the covering fractions of the three types of galaxies and bootstrap the sample 1000 times to estimate the uncertainty. 
The results are shown in the inset of Figure~\ref{HI_CF_type}. The purple, dark blue and orange lines show the covering fraction differences between star-forming and passive galaxies, star-forming and green valley galaxies, and green valley and passive galaxies respectively. 

From the measurements and the best-fit profiles, one can observe two major trends:
\begin{itemize}
    \item At  $1 \, r_{vir}$, the covering fraction of star-forming galaxies is higher than the covering fractions of passive galaxies and green valley galaxies by $\Delta f_{c}\simeq 0.3$ with $\simeq 4.75\sigma$ and $\simeq 2.75\sigma$ significances respectively. 
    {We note that at $\sim1.3$ $r_{vir}$, $\Delta f_{c}$ is $\simeq 0.24$ between star-forming and green valley galaxies detected with $3.59\sigma$.} 
    On the other hand, the covering fractions of passive galaxies and green valley galaxies (orange lines) are consistent with each other at 1 $r_{vir}$ and beyond. 
    
    \item  At 0.5 $r_{vir}$, the covering fraction difference $\Delta f_{c} \simeq 0.36$ between star-forming and passive galaxies is detected with $\simeq 7.06\sigma$ significance, while the covering fraction of green valley galaxies is in between that of star-forming and passive galaxies. The covering fraction of green valley galaxies moves toward that of star-forming galaxies at smaller scales. 
    
    \item The transition scale is $0.76 \, r_{vir} (\pm0.24)$ beyond which $\Delta f_{c}$ between star-forming and green valley galaxies deviates by more than $2\sigma$. 
\end{itemize}
These measurements show that the cool CGM of green valley galaxies resembles star-forming galaxies in the inner regions and passive galaxies at larger radii.

\begin{table}[t]
\centering
\begin{tabular*}{\columnwidth}{@{\extracolsep{\fill}}lccc}
\hline
Galaxy type & $\alpha$ & $\beta$ & $\kappa_0$ \\
\hline
Star-forming 
& $8.33^{+2.35}_{-1.57}$ 
& $\phantom{-}0.14^{+0.02}_{-0.03}$ 
& $0.92^{+0.07}_{-0.04}$ \\

Passive 
& $5.18^{+7.76}_{-1.70}$ 
& $\phantom{-}0.09^{+0.10}_{-0.15}$ 
& $0.61^{+0.17}_{-0.14}$ \\

green valley 
& $5.72^{+3.30}_{-1.49}$ 
& $-0.09^{+0.10}_{-0.15}$ 
& $0.94^{+0.06}_{-0.10}$ \\
\hline
\end{tabular*}
\caption{Best-fit parameters of the HI covering fraction model. The quoted uncertainties are the 16th--84th percentile bootstrap intervals.} %% caption needs to be modified
\label{tab:hi-small-model-parameters}
\end{table}

\subsection{HI kinematics}
We now compare gas kinematics around the three types of galaxies. 
For each type of galaxies, we separate the sample into two halo mass bins by the median of halo mass and calculate standard deviation of the relative velocities between the central velocities of absorption lines and the redshifts of the galaxies. 
We use the median absolute deviation (MAD) as the estimator and scale the MAD value to the standard deviation. 
The upper and lower panels of Figure~\ref{f7} show the results for star-forming, green valley, and passive galaxies within 1 $r_{vir}$ and $1<r_{p}/r_{vir}<2$ respectively. We also show the dark matter velocity dispersion as a function of halo mass from \citet[][]{Elahi_2018},
\begin{align*}
    \sigma_m \approx 430\left(\frac{\text{M}_{\text{halo}}}{10^{14}\text{M}_{\odot}}\right)^{\frac{1}{3}} \ \text{km}\ \text{s}^{-1}.
\end{align*}
The results show that within 1 $r_{vir}$, the overall gas velocity dispersion increases with halo mass and the values are consistent with the dark matter velocity dispersion except for the highest halo mass bin of passive galaxies. For the $\sim10^{13} M_{\odot}$ measurement around passive galaxies, the gas velocity dispersion is approximately 120 km/s while the dark matter velocity dispersion is $\sim 200$ km/s. The ratio between the two is $\sim 0.6$. 
We note that a similar trend is observed in gas traced by MgII absorption lines around massive passive galaxies \citep[e.g.,][]{Zhu_LRG, Lan_2018, Chang_2026}. 
At larger scale between 1 and 2 $r_{vir}$, gas kinematics around star-forming, green valley, and passive galaxies, follows a similar trend as the measurements within the halo. 
We note that the low velocity dispersion of green valley galaxies of $10^{12.5} M_{\odot}$ is possibly due to the small sample size. We conclude that no significant different behavior of gas kinematics is observed around star-forming, green valley, and passive galaxies.

\section{Discussion}
Our results show that the HI covering fraction of green valley galaxies at $r_{p}\geq r_{vir}$ is consistent with that of passive galaxies and lower than the covering fraction of star-forming galaxies by $\Delta f_{c}\simeq 0.3$ ($\sim 3\sigma$ detection). This 
indicates that (1) the quenching of star formation in galaxies correlates with the gas distribution and cool gas abundance at $\sim 1$ $r_{vir}$ scale and (2) the transformation of the gas distribution at that scale occurs prior to the complete transformation of galaxy colors.
This correlation is also seen in the SIMBA simulations \citep[][]{2023MNRAS.519.5514A}. The authors found that the neutral hydrogen overdensities between 0.75 and 1.25 $r_{200}$ around passive and green valley galaxies are consistent with each other, while the neutral hydrogen overdensity around star-forming galaxies is higher than the other two populations at such scales. They also reached the same conclusion that the CGM transformation is before the fully stop of star-formation in galaxies.

Here we discuss possible mechanisms that can account for the connection between the reduction of the HI CGM at $\sim1 \, \rm r_{vir}$ and the quenching of green valley galaxies:
\begin{itemize}
    \item \textbf{Gas strangulation:} The gas strangulation scenario \citep[e.g.,][]{Feldmann_2015, Peng_2015, Feldmann_2016, Whitaker_2026} indicates that the cessation of star formation can be due to a reduction of gas supply from the intergalactic medium to the galaxies. Simulations have found that such a mechanism can indeed transform high-redshift galaxies into quiescent states without involving feedback from supermassive black holes \citep[e.g.,][]{Feldmann_2015, Feldmann_2016}. Local galaxy properties, such as stellar metallicity, also support this scenario \citep[e.g.,][]{Peng_2015,Trussler_2020}. This scenario can explain the link between the reduction of HI covering fraction at large scales and the decrease of star-formation activities of galaxies. However, we note that the expected gas strangulation timescale is about 4 Gyr \citep[e.g.,][]{Peng_2015}, while a recent study \citep[][]{Lin_2026} shows that a large fraction of local green valley galaxies undergoes quenching in timescale shorter than 1 Gyr, challenging this scenario. 
    
    \item \textbf{AGN Feedback:} AGN feedback \citep[see][for a review]{Fabian_2012} is another possible mechanism that can link the quenching of galaxies and the gas content in the CGM. For example, \citet[][]{Oppenheimer_2020} show that black hole feedback implemented in the EAGLE simulation can remove gas beyond the virial radius and further reduce gas accretion and star-formation. Similar trends are found in other studies \citep[e.g.,][]{Davies_2020, Sorini_2022}.
    In \citet[][]{Oppenheimer_2020}, the timescale for AGN feedback pushing gas beyond virial radius is about 100 Myr. This can reduce the HI content at large scale and transform the CGM properties of galaxies into the CGM properties of passive galaxies prior to the color transformation of the galaxies, aligning with our observational results. 
    
    \item \textbf{Environmental effect:} The reduction of gas content at larger scales around green valley and passive galaxies can also be explained by the environmental effect. For galaxies falling into groups and clusters, the ram-pressure \citep[][]{Gunn_1972} is expected to remove gas in and around galaxies, starting from gas at the outskirt \citep[e.g.][]{Burchett_2018, Boselli_2022}. Without gas fuel, galaxies are expected to evolve into passive galaxies. This mechanism can also explain the link between gas content at the outskirt of halos and galaxy star-formation activities. We note that while including environmental information is beyond the scope of this work, in future studies, one can further control the galaxy environments and test whether the CGM properties observed in this work depend on the environments. 
\end{itemize}
On the other hand, our results show that the HI covering fraction of green valley galaxies in the inner region ($\lesssim0.8 r_{vir}$) is higher than that of passive galaxies and closer to that of star-forming galaxies, albeit with larger uncertainty owing to the smaller sample size. This trend can be explained by the gas associated with the residual star formation activity of green valley galaxies, such as the gas ejected from the earlier star-formation activities.

\section{Conclusions}
We utilize DESI BGS galaxies and the HST-COS archival quasar spectra to systematically investigate the HI CGM properties of green valley galaxies. We use 542 star-forming, 126 green valley, and 377 passive galaxies classified based on their stellar mass and NUV-r color with background quasars within 2 virial radius or 500 kpc. We measure the HI column density, covering fraction, and gas kinematics of these three types of galaxies and compare their differences. Our findings are: 
% \clearpage
\begin{enumerate}
    \item Both HI column density and covering fractions decrease as a function of distance for all types of galaxies and stellar mass ranges, indicating a universal decreasing trend of cool neutral gas around galaxies.
    
    \item The HI covering fraction of each type of galaxies for different stellar mass measured in $r_{p}/r_{vir}$ space are consistent with each other. This suggests that the gas distribution is regulated by the gravitational potential of the systems. 
    
    \item The HI covering fraction of star-forming galaxies is higher than that of passive galaxies within 1.5 $r_{vir}$. Such a difference is detected with $\simeq  7\sigma$ at 0.5 $r_{vir}$. 
    
    \item At smaller scale $r_{p}\lesssim0.8 \, r_{vir}$, the covering fraction of green valley galaxies is similar to that of star-forming galaxies, while at larger scales $r_{p}\gtrsim0.8 \, r_{vir}$, the covering fraction of green valley galaxies decreases and reaches the level of the covering fraction of passive galaxies. The covering fraction differences at $\sim 1-1.3\, r_{vir}$ between green valley and star-forming galaxies are detected with $\simeq 3\sigma$. 

    \item In terms of gas kinematics, the velocity dispersion of gas around galaxies is overall consistent with dark matter velocity dispersion except for the highest mass halos with $>10^{13} M_{\odot}$ which show lower velocity dispersion of gas than dark matter. 
\end{enumerate}

These results indicate that the transformation of galaxy properties is linked to the transformation of the CGM properties. The consistency of the covering fractions of green valley and passive galaxies at larger scales suggests that the quenching of star formation correlates with the HI gas content at $\sim 1 r_{vir}$ scales. It further indicates that the timescale for quenching mechanisms affecting the properties of gas at larger scales is shorter than the timescale for galaxies to completely stop star formation and transform their colors from blue to red.
These results illustrate that the statistical properties of the HI CGM of green valley galaxies obtained in this work contain crucial information about how galaxies quench, offering a new constraint on the galaxy evolution models. 

\section*{Data Availability}
All data points shown in the figures and the entire list of quasars used to measure HI, including QSO name, Program ID, and PI Name are available at \href{https://zenodo.org/records/22656377}{Zenodo}.

\section*{acknowledgments}
We thank Simon Weng and Siwei Zou for their comments and suggestions for the early version of this paper. We also thank Yining Huang for helpful discussions in the early stages of this project.
JTF and TWL acknowledge supports from National Science and Technology Council (MOST 111-2112-M-002-015-MY3, NSTC 113-2112-M-002-028-MY3), Yushan Fellow Program by the Ministry of Education (MOE) (NTU-110VV007, NTU-111VV007-2, NTU-112VV007-3, NTU-113VV007-4, and NTU-114VV007-5), and MOE-115-YSFMS-0003-001-P2 (NTU 115V2020-1). 

This material is based upon work supported by the U.S. Department of Energy (DOE), Office of Science, Office of High-Energy Physics, under Contract No. DE–AC02–05CH11231, and by the National Energy Research Scientific Computing Center, a DOE Office of Science User Facility under the same contract. Additional support for DESI was provided by the U.S. National Science Foundation (NSF), Division of Astronomical Sciences under Contract No. AST-0950945 to the NSF’s National Optical-Infrared Astronomy Research Laboratory; the Science and Technology Facilities Council of the United Kingdom; the Gordon and Betty Moore Foundation; the Heising-Simons Foundation; the French Alternative Energies and Atomic Energy Commission (CEA); the Secretariat of Science, Humanities, Technology and Innovation (SECIHTI) of Mexico; the Ministry of Science, Innovation and Universities of Spain (MICIU/AEI/10.13039/501100011033), and by the DESI Member Institutions: \url{https://www.desi.lbl.gov/collaborating-institutions}. Any opinions, findings, and conclusions or recommendations expressed in this material are those of the author(s) and do not necessarily reflect the views of the U. S. National Science Foundation, the U. S. Department of Energy, or any of the listed funding agencies.

The authors are honored to be permitted to conduct scientific research on I'oligam Du'ag (Kitt Peak), a mountain with particular significance to the Tohono O’odham Nation.

This publication makes use of data products from the Wide-field Infrared Survey Explorer, which is a joint project of the University of California, Los Angeles, and the Jet Propulsion Laboratory/California Institute of Technology, funded by the National Aeronautics and Space Administration.

This research has made use of the HSLA database, developed and maintained at STScI, Baltimore, USA. 

The authors used generative AI (GAI) in the research and writing process. Following the GAIDeT taxonomy (2026), the following tasks were delegated to GAI tools under full human supervision: literature search and systematization (supplemented by an independent NASA ADS search), code generation and optimization, data curation and organization, data analysis, visualization, reproducibility testing, text generation (subsequently rewritten by the authors), and
proofreading and editing. The tools used were OpenAI models accessed through
Codex (gpt-5.4, gpt-5.4-mini, gpt-5.5, gpt-5.6-terra, gpt-5.6-sol, gpt-6-astra). The authors take full responsibility for the manuscript.

\software{Astropy \citep{astropy13,astropy18,astropy22}, Numpy \citep{numpy}, Scipy \citep{scipy}, Matplotlib \citep{Hunter2007}, Codex\footnote{\hyperlink{https://openai.com/zh-Hant/index/introducing-codex/?utm_source=chatgpt.com}{Introduction to Codex}} \citep{2021arXiv210703374C}}

\bibliography{ref}{}
\bibliographystyle{aasjournal}

\end{document}